\documentclass[11pt,a4paper]{article}
\usepackage[margin=2.5cm]{geometry}
\usepackage{amsmath,amsthm,amsfonts,amssymb,cite}
\usepackage{lmodern}
\usepackage[T1]{fontenc}
\usepackage[labelfont=bf]{caption}
\usepackage[hidelinks]{hyperref}
\counterwithin{table}{section}

\newtheorem{theorem}{Theorem}[section]
\newtheorem{proposition}{Proposition}[section]
\newtheorem{lemma}{Lemma}[section]
\newtheorem{corollary}{Corollary}[section]
\newtheorem{conjecture}{Conjecture}[section]

\newcommand{\bh}{\hat b}
\newcommand{\ch}{\hat c}
\newcommand{\D}{\mathrm{D}}

\title{A Sharp Density Threshold for Pinwheel Covering\\ with Three Distinct Periods}
\author{Aarav Jalan\\[1mm] \small Independent Researcher, Ahmedabad, India\\ \small \texttt{aaravjalan.chess@gmail.com}}
\date{}

\begin{document}
\maketitle

\begin{abstract}
 \noindent
In pinwheel covering, a task must be performed in every time slot by one of finitely many agents, and each agent
may work at most once in any window of consecutive slots whose length is its period. The density of an instance is
the sum of the reciprocals of the periods. Density at least one is necessary for a schedule to exist, but it is not
sufficient, and it is known that a density of about 1.264 is the optimal general guarantee. We study instances whose
periods take at most three distinct values, and prove that every such instance with density at least thirteen
twelfths admits a schedule. This constant is best possible. The proof combines a folding reduction with an exact
identity for the density lost through rounding, and reduces the remaining cases to three configurations, each with
an explicit periodic schedule. The construction yields a schedule in which the agent assigned to any slot can be
computed with a constant number of arithmetic operations. We also prove, for every number of distinct periods, a
lower bound on the corresponding density threshold.


 \end{abstract}

\section{Introduction}

A task must be performed in each of the time slots $1,2,3,\dots$, and there are $k$ agents available. Agent $i$ has
a positive integer \emph{period} $a_i$: two slots in which agent $i$ works must be at least $a_i$ apart.
Equivalently, agent $i$ works at most once in any $a_i$ consecutive slots. The problem is to decide whether the agents
can perform the task forever. This is the covering version of pinwheel scheduling, also called pinwheel covering
or discretized point patrolling \cite{KKK25,KK26,Mis26}. In the original packing version, introduced by Holte et al.\
\cite{HMRTV89}, each task must instead be performed at least once in every $a_i$ consecutive slots.

The \emph{density} of an instance $A=(a_1,\dots,a_k)$ is $\D(A)=\sum_{i}1/a_i$. Agent $i$ can perform at most a
fraction $1/a_i$ of the work in the long run, so $\D(A)\ge1$ is necessary for a schedule to exist. It is not
sufficient: the instance $(2,3,5)$ has density $31/30$ but no schedule. For packing, Chan and Chin conjectured that
density at most $5/6$ always suffices \cite{CC93}, and Kawamura proved this \cite{Kaw26}. For packing instances with at
most three distinct periods, the bound $5/6$ is due to Lin and Lin \cite{LL97}, and for at most two distinct periods
density at most $1$ suffices \cite{HRTV92}. For covering, Kawamura and Kobayashi \cite{KK26} and, independently,
Mishra \cite{Mis26} proved that density at least $\alpha^*=\sum_{n\ge0}1/(2^n+1)\approx1.264$ always suffices, and
that $\alpha^*$ is optimal. This answered a question of Kawamura and Soejima \cite{KS20}. Both proofs reduce the
problem to finitely many instances that are verified by computer. Deciding whether a given covering instance is
schedulable is NP-hard \cite{KM26}, which makes simple sufficient conditions of this kind particularly useful.

For $k\ge2$, let $\delta_k$ be the infimum of all $\delta$ such that every covering instance whose periods take at
most $k$ distinct values and whose density is at least $\delta$ admits a schedule. Then $\delta_2=1$
(Theorem~\ref{thm:two}), and $\delta_k\le\alpha^*$ for all $k$. Our main result determines $\delta_3$.

\begin{theorem}\label{thm:main}
Every covering instance whose periods take at most three distinct values and whose density is at least $13/12$
admits a schedule. For every $\varepsilon>0$ there is an instance with three distinct periods and density greater
than $13/12-\varepsilon$ that admits no schedule. In particular, $\delta_3=13/12$.
\end{theorem}

Thus the covering threshold for three distinct periods lies $1/12$ above $1$, while the packing threshold of Lin and
Lin \cite{LL97} lies $1/6$ below $1$. Both thresholds admit sharp obstruction families involving the periods $2$ and $3$, while the covering threshold
also admits an extremal family based on the periods $3$ and $4$.

We also prove two further results. Theorem~\ref{thm:k} gives a lower bound on $\delta_k$ for every $k$, which is
sharp for $k=2,3$. Theorem~\ref{thm:alg} shows that the schedules constructed in the proof of
Theorem~\ref{thm:main} are periodic with an explicit period, and that the agent assigned to any given slot can be
computed with a constant number of arithmetic operations.

\paragraph{Method and relation to earlier work.} The lower bound uses instances in which a few agents with small
periods cannot cover a long run of consecutive slots. This forces the remaining agents to work too often; the
underlying obstruction for the periods $2,3,5,9,\dots$ is due to Kawamura and Soejima \cite{KS20}. The upper bound has
three ingredients. The first is \emph{folding}: the agents with the smallest period take a balanced (Beatty) set of
slots, and on the remaining slots the other agents behave like an instance with two periods. This is a covering
analogue of the fold operation of Kawamura \cite{Kaw26}. It differs from the reduction in \cite[Lemma~6]{KKK25}, which
passes to an instance with bounded periods at a controlled loss of density: our folding eliminates an entire team, and the exact rounding-loss identity measures what this elimination
costs. Balanced sets of this kind are also used in \cite{FMO26}. The second ingredient is an exact identity
for the density lost through rounding (Lemma~\ref{lem:identity}). It shows that folding succeeds whenever the middle
period is at least $12$. The third is a finite analysis of the remaining cases. It leaves exactly three exceptional
configurations, and each admits an explicit periodic schedule. One of these schedules appears in
\cite[Section~1]{KK26}. Computational experiments motivated the analysis, but the proof is independent of them. To
the best of our knowledge, the threshold $\delta_3$ has not been determined before.

\section{Preliminaries}

An \emph{instance} is a finite list $A=(a_1,\dots,a_k)$ of positive integers. A \emph{schedule} for $A$ is a map $S$
from the set of slots $\{1,2,3,\dots\}$ to $\{1,\dots,k\}$ such that $S(n)=S(m)=i$ and $n<m$ imply $m-n\ge a_i$. If a
schedule exists, $A$ is \emph{schedulable}. Assigning exactly one agent to each slot is no restriction, since removing
an agent from a slot never violates a constraint. A \emph{team} $[a;x]$ is a set of $x$ agents of common period $a$.
Every instance is a union of teams with distinct periods, and a team $[a;x]$ contributes $x/a$ to the density.

\begin{lemma}\label{lem:basic}
Let $A$ be an instance.
\begin{itemize}
\item[(a)] If $A$ is schedulable, then $\D(A)\ge1$.
\item[(b)] If $A$ is schedulable, so is every instance obtained from $A$ by adding agents or by decreasing periods.
\item[(c)] If $A$ contains a team $[a;x]$ with $x\ge a$, then $A$ is schedulable.
\end{itemize}
\end{lemma}

\begin{proof}
(a) In slots $1,\dots,N$, agent $i$ works at most $\lceil N/a_i\rceil<N/a_i+1$ times, so $N<N\,\D(A)+k$; let
$N\to\infty$. (b) The same schedule remains valid. (c) Let the $j$-th agent of the team work in the slots $n\equiv
j\pmod a$, for $1\le j\le a$.
\end{proof}

\begin{lemma}\label{lem:team}
A team $[a;x]$ can cover a set $T$ of slots if and only if every $a$ consecutive slots contain at most $x$ elements
of $T$.
\end{lemma}

\begin{proof}
The condition is clearly necessary. Conversely, write $T=\{t_1<t_2<\cdots\}$ and assign $t_j$ to agent
$1+((j-1)\bmod x)$ (round-robin). If $t_{j+x}-t_j<a$, then the $a$ consecutive slots starting at $t_j$ contain the $x+1$ elements
$t_j,\dots,t_{j+x}$ of $T$, a contradiction.
\end{proof}

For a real number $\alpha>1$, let $E_\alpha$ be the set of slots $n$ such that the interval $(n-1,n]$ contains a
multiple of $\alpha$. For example, $E_{5/2}=\{3,5,8,10,13,15,\dots\}$.

\begin{lemma}\label{lem:balanced}
Let $\alpha>1$. Every $L$ consecutive slots contain $\lfloor L/\alpha\rfloor$ or $\lceil L/\alpha\rceil$ elements of
$E_\alpha$, and the slots $1,\dots,n$ contain exactly $\lfloor n/\alpha\rfloor$ of them. If $x<a$, the team $[a;x]$ can
cover $E_{a/x}$.
\end{lemma}

\begin{proof}
An interval of length $1<\alpha$ contains at most one multiple of $\alpha$. Hence the slots $m+1,\dots,m+L$ contain
exactly $\lfloor (m+L)/\alpha\rfloor-\lfloor m/\alpha\rfloor$ elements of $E_\alpha$, and this number is
$\lfloor L/\alpha\rfloor$ or $\lceil L/\alpha\rceil$. Taking $m=0$ gives the second claim. For the last claim, every $a$
consecutive slots contain at most $\lceil a\cdot x/a\rceil=x$ elements of $E_{a/x}$; apply Lemma~\ref{lem:team}.
\end{proof}

\section{Two distinct periods}

\begin{theorem}\label{thm:two}
An instance consisting of two teams $[a;x]$ and $[b;y]$ is schedulable if and only if $x/a+y/b\ge1$.
\end{theorem}

\begin{proof}
Necessity is Lemma~\ref{lem:basic}(a). For sufficiency we may assume $x<a$, by Lemma~\ref{lem:basic}(c). The first team
covers $E_{a/x}$ (Lemma~\ref{lem:balanced}). By Lemma~\ref{lem:balanced}, every $b$ consecutive slots contain at least
$\lfloor bx/a\rfloor$ elements of $E_{a/x}$, hence at most
$b-\lfloor bx/a\rfloor=\lceil b(1-x/a)\rceil\le\lceil b\cdot y/b\rceil=y$ other slots. By Lemma~\ref{lem:team}, the
second team covers the remaining slots.
\end{proof}

This is the covering counterpart of the packing result of Holte et al.\ \cite{HRTV92}; a short proof of the latter is
given in \cite{Kaw26}.

\section{Lower bounds}

\begin{lemma}\label{lem:block}
Let $A'$ be an instance whose agents cannot cover $L$ consecutive slots, and let $z\ge1$. Then the instance obtained
from $A'$ by adding $z$ agents of period $Lz+1$ is not schedulable.
\end{lemma}

\begin{proof}
Suppose a schedule exists, and call the added agents \emph{long}. By hypothesis, every $L$ consecutive slots contain a
slot covered by a long agent. Let $d$ be such a slot. Each of the $z$ blocks $[d+1,d+L],\dots,[d+(z-1)L+1,d+zL]$
contains another one, so the $Lz+1$ consecutive slots $d,\dots,d+zL$ contain at least $z+1$ slots covered by long
agents. But $z$ agents of period $Lz+1$ can work at most $z$ times in $Lz+1$ consecutive slots.
\end{proof}

\begin{theorem}\label{thm:barrier}
For every integer $a\ge2$, the $a-1$ agents of period $a$ together with one agent of period $a+1$ cannot cover $2a$
consecutive slots. Consequently, for every $z\ge1$, the instance consisting of $a-1$ agents of period $a$, one agent
of period $a+1$ and $z$ agents of period $2az+1$ is not schedulable. Its density
$\frac{a-1}{a}+\frac1{a+1}+\frac{z}{2az+1}$ increases with $z$ to $1+\frac{a-1}{2a(a+1)}$, which equals $13/12$ for
$a\in\{2,3\}$ and is smaller for $a\ge4$.
\end{theorem}

\begin{proof}
Call the agents of period $a$ \emph{short} and the agent of period $a+1$ \emph{medium}, and suppose they cover the
slots $1,\dots,2a$. A short agent works at most twice in these slots, and if twice, then once in $[1,a]$ and once in
$[a+1,2a]$. The medium agent works at most twice, and if twice, then in slots $i\le a-1$ and $j\ge a+2$. Since these
agents work at most $2(a-1)+2=2a$ times in total, every agent works exactly twice and no slot is covered twice. Put
$j'=j-a$; since $j-i\ge a+1$, we have $i<j'\le a$. The slots $j',\dots,a$ are covered by $a-j'+1$ distinct short
agents. Each of them works again in a slot of $[j'+a,2a]=[j,2a]$ other than $j$, which belongs to the medium agent.
These are $a-j'+1$ distinct slots in a set of size $2a-j=a-j'$, a contradiction. The second statement follows from
Lemma~\ref{lem:block} with $L=2a$. Finally,
$\frac{a-1}a+\frac1{a+1}+\frac1{2a}=1+\frac{a-1}{2a(a+1)}$, and $\frac{a-1}{2a(a+1)}$ equals $\frac1{12}$ for $a=2,3$
and decreases for $a\ge3$.
\end{proof}

For $a=2$ the family begins with $(2,3,5)$ and $(2,3,9,9)$, and for $a=3$ it begins with $(3,3,4,7)$ and
$(3,3,4,13,13)$. Theorem~\ref{thm:barrier} gives the lower bound in Theorem~\ref{thm:main}.

The next lemma is due to Kawamura and Soejima \cite{KS20}; see also \cite[Section~1]{KK26}. We include the short
proof.

\begin{lemma}\label{lem:KS}
For every $m\ge1$, the $m$ agents with periods $2^0+1,2^1+1,\dots,2^{m-1}+1$ cannot cover $2^m$ consecutive slots.
\end{lemma}

\begin{proof}
For $m=1$, an agent of period $2$ cannot cover two consecutive slots. Assume the claim for $m$, and suppose the agents
with periods $2^0+1,\dots,2^m+1$ cover $2^{m+1}$ consecutive slots. The agent of period $2^m+1$ works at most twice in
these slots. If it works twice, in slots $i<j$, then $j-i\ge2^m+1$, and the $j-i-1\ge2^m$ slots strictly between them
are covered by the other $m$ agents. If it works once, the remaining $2^{m+1}-1$ slots form at most two runs, one of
which has length at least $2^m$. If it does not work, all $2^{m+1}$ slots are covered by the other agents. Each case
contradicts the induction hypothesis.
\end{proof}

\begin{theorem}\label{thm:k}
For every $k\ge2$,
\[
\delta_k\ \ge\ \sum_{j=0}^{k-2}\frac{1}{2^j+1}+\frac{1}{2^{k-1}}.
\]
\end{theorem}

\begin{proof}
By Lemmas~\ref{lem:KS} and~\ref{lem:block}, the instance with periods $2^0+1,\dots,2^{k-2}+1$ together with $z$ agents
of period $2^{k-1}z+1$ is not schedulable. It has $k$ distinct periods, and its density
$\sum_{j=0}^{k-2}\frac1{2^j+1}+\frac{z}{2^{k-1}z+1}$ tends to the right-hand side as $z\to\infty$.
\end{proof}

The right-hand side equals $1$, $13/12$, $139/120$ and $869/720$ for $k=2,3,4,5$, and it tends to $\alpha^*$ as
$k\to\infty$. By Theorems~\ref{thm:two} and~\ref{thm:main}, the bound is attained for $k=2$ and $k=3$.

\section{Folding and the rounding-loss identity}

Throughout this section and the next, we consider an instance consisting of three teams
\[
A=[a;x],\qquad B=[b;y],\qquad C=[c;z],\qquad a<b<c,
\]
with density $\D=x/a+y/b+z/c$. By Lemma~\ref{lem:basic}(c) and Theorem~\ref{thm:two}, it suffices to treat the case
\begin{equation}\label{eq:assume}
x<a,\qquad y<b,\qquad z<c,\qquad\text{and every two of the three teams have density less than }1.
\end{equation}
Team $A$ covers $E_{a/x}$. Put $\tau=1-x/a$, call the remaining slots \emph{residual}, and list them as
$f_1<f_2<\cdots$.

\begin{lemma}[Folding]\label{lem:fold}
Every $L$ consecutive slots contain at most $\lceil L\tau\rceil$ residual slots. Consequently, if the agents of $B$ and
$C$, with each period $p$ replaced by $\lceil p\tau\rceil$, admit a schedule $S'$, then the original instance is
schedulable: team $A$ covers $E_{a/x}$, and slot $f_i$ is covered by the agent $S'(i)$.
\end{lemma}

\begin{proof}
By Lemma~\ref{lem:balanced}, every $L$ consecutive slots contain at least $\lfloor Lx/a\rfloor$ elements of $E_{a/x}$,
hence at most $L-\lfloor Lx/a\rfloor=\lceil L\tau\rceil$ residual slots. Suppose an agent of period $p$ covers $f_i$ and
$f_j$ with $i<j$, so that $j-i\ge\lceil p\tau\rceil$. If $f_j-f_i<p$, then the $p$ consecutive slots starting at $f_i$
would contain the $j-i+1$ residual slots $f_i,\dots,f_j$, so $j-i+1\le\lceil p\tau\rceil$, a contradiction.
\end{proof}

Let $\bh=\lceil b\tau\rceil$ and $\ch=\lceil c\tau\rceil$. By Lemma~\ref{lem:fold} and Theorem~\ref{thm:two} we obtain
the following.

\begin{corollary}[Fold test]\label{cor:fold}
If $y/\bh+z/\ch\ge1$, the instance is schedulable.
\end{corollary}

For example, $(2,3,8,8)$ has $\tau=1/2$ and folded periods $2,4,4$, with $1/2+2/4=1$, so it is schedulable. For
$(2,3,9,9)$ the folded instance $(2,5,5)$ has density $9/10$, and this instance is indeed not schedulable by
Theorem~\ref{thm:barrier}.

Let $d=a-x$, so that $\tau=d/a$, and define the integers
\[
s=a\bh-bd,\qquad t=a\ch-cd,\qquad e=\bh-y,\qquad h=e\ch-z\bh.
\]
Since $\bh=\lceil bd/a\rceil$ and $\ch=\lceil cd/a\rceil$, we have $0\le s,t\le a-1$. Moreover $y/b<\tau$ by
\eqref{eq:assume}, so $y<b\tau\le\bh$ and $e\ge1$. Finally, $y/\bh+z/\ch<1$ holds if and only if $z\bh<e\ch$, that is,
$h\ge1$. Thus the fold test fails exactly when $h\ge1$.

\begin{lemma}[Exact rounding-loss identity]\label{lem:identity}
In the setting \eqref{eq:assume},
\[
\D-1=\frac{ys}{a\bh b}+\frac{et-ah}{a\bh c}.
\]
In particular, if the fold test fails, then $\D-1\le\frac{ys}{a\bh b}+\frac{et-a}{a\bh c}$.
\end{lemma}

\begin{proof}
Using $bd=a\bh-s$, $cd=a\ch-t$, $z=(e\ch-h)/\bh$ and $d/a=(d/a)(y+e)/\bh$, we obtain
\[
\D-1=\frac yb+\frac zc-\frac da
=\Bigl(\frac{yd}{a\bh-s}-\frac{dy}{a\bh}\Bigr)+\Bigl(\frac{d(e\ch-h)}{\bh(a\ch-t)}-\frac{de}{a\bh}\Bigr).
\]
The first bracket equals $\frac{yds}{a\bh(a\bh-s)}=\frac{ys}{a\bh b}$. The second equals
$\frac{d}{\bh}\cdot\frac{a(e\ch-h)-e(a\ch-t)}{a(a\ch-t)}=\frac{d(et-ah)}{a\bh\cdot cd}=\frac{et-ah}{a\bh c}$. The
inequality follows from $h\ge1$.
\end{proof}

\begin{corollary}\label{cor:large}
If the fold test fails, then $\D<1+1/b$. Hence, if $b\ge12$ and $\D\ge13/12$, the fold test succeeds.
\end{corollary}

\begin{proof}
Since $s<a$ and $t<a$, Lemma~\ref{lem:identity} gives
$\D-1<\frac{y}{\bh b}+\frac{e-1}{\bh c}\le\frac{y+e-1}{\bh b}=\frac{\bh-1}{\bh b}<\frac1b$.
\end{proof}

\section{Proof of the upper bound}

It remains to treat $b\le11$. Three pairs of teams play a special role; we call
\[
K_1=\{[3;1],[5;3]\},\qquad K_2=\{[4;1],[7;5]\},\qquad K_3=\{[5;2],[7;4]\}
\]
the \emph{exceptional kernels}.

\begin{proposition}\label{prop:small}
Assume \eqref{eq:assume}, $b\le11$ and $\D\ge13/12$. If the fold test fails, then $\{A,B\}$ is an exceptional kernel.
\end{proposition}

\begin{proof}
Fix $a,x,b$; this determines $d,\tau,\bh$ and $s$, and $y$ ranges over $1\le y\le\bh-1$. Suppose the fold test fails
and $\D\ge13/12$. Write $W(y)=\frac{ys}{a\bh b}$.

\emph{Case 1: $y=\bh-1$.} Then $e=1$, and $t-ah<0$, so Lemma~\ref{lem:identity} gives $\D-1<W(\bh-1)$. Hence
\begin{equation}\label{eq:case1}
12(\bh-1)s>a\bh b,
\end{equation}
and in particular $12s>ab$. Table~\ref{tab:A} lists all $22$ triples $(a,x,b)$ with $x<a<b\le11$ and $12s>ab$. Exactly
three of them satisfy \eqref{eq:case1}: $(3,1,5)$, $(4,1,7)$ and $(5,2,7)$, with $\bh=4,6,5$. For $y=\bh-1$ these are
the kernels $K_1,K_2,K_3$. For all other triples, $W(\bh-1)\le1/12$. Equality holds only for $(a,x,b)=(2,1,3)$ and
$(3,2,4)$. Both have $\bh=2$, so for them Case~1 is the only case, and $\D-1<W(\bh-1)=1/12$.

\emph{Case 2: $y\le\bh-2$.} Then $e\ge2$, so $\bh\ge3$, and the two triples with equality in Case~1 do not occur.
Since $t\le a-1$ and $c\ge b+1$, Lemma~\ref{lem:identity} gives $\D-1\le F(y)$, where
\[
F(y)=\frac{ys}{a\bh b}+\frac{\bigl((\bh-y)\frac{a-1}{a}-1\bigr)^+}{\bh(b+1)},\qquad u^+=\max(u,0).
\]
As the sum of a linear function and the positive part of a linear function, $F$ is convex. Hence on $[1,\bh-1]$ it is
bounded by $\max\{F(1),F(\bh-1)\}$, and $F(\bh-1)=W(\bh-1)<1/12$ unless $(a,x,b)$ is one of the three triples found in
Case~1. We show $F(1)<1/12$. For $b\le7$, Table~\ref{tab:B} lists all $24$ triples with $\bh\ge3$, and the largest
value is $109/1400<1/12$. Let $8\le b\le11$. If the positive part in $F(1)$ vanishes, then
$F(1)=\frac{s}{a\bh b}<\frac1{\bh b}<\frac1{12}$. Otherwise, with $u=\frac{a-1}a$ and $\frac sa\le u$,
\[
F(1)\le\frac1{b+1}\Bigl(u+\frac{u/b-1}{\bh}\Bigr).
\]
The right-hand side increases with $u$ and with $\bh$. Since $a\le b-1$ and $\bh\le\lceil b-b/a\rceil\le b-1$, we may
take $u=\frac{b-2}{b-1}$ and $\bh=b-1$. This gives $F(1)\le\frac{143}{1764},\frac{439}{5760},\frac{638}{8910},
\frac{889}{13200}$ for $b=8,9,10,11$, all less than $\frac1{12}$.

\emph{The triples of Case~1 with $y\le\bh-2$.} For $(3,1,5)$: $F(1)=\frac3{40}$ and $F(2)=\frac{29}{360}$. For
$(4,1,7)$, by convexity on $[1,4]$ it suffices that $F(1)=\frac{101}{1344}$ and $F(4)=\frac{55}{672}$. For $(5,2,7)$:
$F(1)=\frac{109}{1400}$ and $F(2)=\frac{113}{1400}$. For $y=3$ we have $e=2$, and the term $\frac{et-a}{a\bh c}$ is
positive only if $t\ge3$. Since $t\equiv-3c\equiv2c\pmod 5$, this forces $c\equiv4\pmod5$ with $t=3$ and $c\ge9$, or
$c\equiv2\pmod5$ with $t=4$ and $c\ge12$. Hence that term is at most $\max\{\frac1{225},\frac1{100}\}$, and
$\D-1\le\frac{12}{175}+\frac1{100}=\frac{11}{140}<\frac1{12}$.

In all cases other than the exceptional kernels, we obtain $\D-1<1/12$, a contradiction.
\end{proof}

A short script in exact rational arithmetic that recomputes Tables~\ref{tab:A} and~\ref{tab:B}, the bounds above,
the schedules of Proposition~\ref{prop:kernels} and the construction of Theorem~\ref{thm:alg} is provided as an
ancillary file with this preprint. The proofs do not depend on it.

\begin{table}[h]
\centering\footnotesize
\begin{tabular}{cccccccc|cccccccc}
\hline
$a$&$x$&$b$&$\bh$&$s$&$12(\bh{-}1)s$&&$a\bh b$ & $a$&$x$&$b$&$\bh$&$s$&$12(\bh{-}1)s$&&$a\bh b$\\
\hline
2&1&3&2&1&12&$=$&12 & 5&2&7&5&4&192&$>$&175\\
3&2&4&2&2&24&$=$&24 & 6&5&7&2&5&60&$<$&84\\
2&1&5&3&1&24&$<$&30 & 6&4&7&3&4&96&$<$&126\\
3&1&5&4&2&72&$>$&60 & 5&3&8&4&4&144&$<$&160\\
4&3&5&2&3&36&$<$&40 & 7&6&8&2&6&72&$<$&112\\
4&2&5&3&2&48&$<$&60 & 7&5&8&3&5&120&$<$&168\\
5&4&6&2&4&48&$<$&60 & 5&1&9&8&4&336&$<$&360\\
5&3&6&3&3&72&$<$&90 & 7&3&9&6&6&360&$<$&378\\
3&2&7&3&2&48&$<$&63 & 8&7&9&2&7&84&$<$&144\\
4&1&7&6&3&180&$>$&168 & 7&2&10&8&6&504&$<$&560\\
5&4&7&2&3&36&$<$&70 & 9&8&10&2&8&96&$<$&180\\
\hline
\end{tabular}
\caption{All triples $(a,x,b)$ with $x<a<b\le11$ and $12s>ab$ (Case~1 of Proposition~\ref{prop:small}). Here
$d=a-x$, $\bh=\lceil bd/a\rceil$ and $s=a\bh-bd$.}
\label{tab:A}
\end{table}

\begin{table}[h]
\centering\footnotesize
\begin{tabular}{cccccc|cccccc|cccccc}
\hline
$a$&$x$&$b$&$\bh$&$s$&$F(1)$ & $a$&$x$&$b$&$\bh$&$s$&$F(1)$ & $a$&$x$&$b$&$\bh$&$s$&$F(1)$\\
\hline
3&1&4&3&1&$1/20$ & 4&1&6&5&2&$31/420$ & 4&1&7&6&3&$101/1344$\\
2&1&5&3&1&$1/30$ & 5&3&6&3&3&$13/210$ & 5&3&7&3&1&$29/840$\\
3&1&5&4&2&$3/40$ & 5&2&6&4&2&$1/15$ & 5&2&7&5&4&$109/1400$\\
4&2&5&3&2&$11/180$ & 5&1&6&5&1&$73/1050$ & 5&1&7&6&2&$121/1680$\\
4&1&5&4&1&$31/480$ & 2&1&7&4&1&$15/448$ & 6&4&7&3&4&$5/84$\\
2&1&6&3&0&$0$ & 3&2&7&3&2&$23/504$ & 6&3&7&4&3&$29/448$\\
3&1&6&4&0&$1/28$ & 3&1&7&5&1&$43/840$ & 6&2&7&5&2&$19/280$\\
4&2&6&3&0&$1/42$ & 4&2&7&4&2&$51/896$ & 6&1&7&6&1&$47/672$\\
\hline
\end{tabular}
\caption{All triples $(a,x,b)$ with $x<a<b\le7$, $\bh\ge3$ and $1/b<\tau$, with the value $F(1)$ (Case~2 of
Proposition~\ref{prop:small}). The largest value is $109/1400$.}
\label{tab:B}
\end{table}

\begin{proposition}\label{prop:kernels}
Assume \eqref{eq:assume}. If $\{A,B\}$ is an exceptional kernel and $\D\ge13/12$, then the instance is schedulable.
\end{proposition}

\begin{proof}
For each kernel we repeat a block of $L$ slots, in which $\mathsf A$ and $\mathsf B$ denote slots covered by teams $A$
and $B$, and $\mathsf R$ denotes a residual slot, left for team $C$:
\[
\begin{gathered}
K_1:\ \mathsf{R\,B\,A\,B\,B\,A\,B}\ \ (L=7),\qquad
K_2:\ \mathsf{R\,B\,A\,B\,B\,B\,A\,B\,B}\ \ (L=9),\\
K_3:\ \mathsf{B\,R\,B\,A\,A\,B\,B\,B\,A\,A}\ \ (L=10).
\end{gathered}
\]
Within each team, slots are assigned round-robin, so by Lemma~\ref{lem:team} it suffices to bound the number of slots
of each team in every window. We use the following observation: if consecutive slots of some kind are separated by
gaps any $m$ consecutive of which sum to at most $w$, then every $w$ consecutive slots contain at least $m$ slots of
that kind.
\begin{itemize}
\item $K_1$: the $\mathsf A$-slots have gaps $3,4$, as required for $[3;1]$. The slots not labelled $\mathsf B$ have
gaps $2,3,2$; any two consecutive gaps sum to at most $5$. So every $5$ consecutive slots contain at most $3$
$\mathsf B$-slots, as required for $[5;3]$.
\item $K_2$: the $\mathsf A$-slots have gaps $4,5$. The slots not labelled $\mathsf B$ have gaps $2,4,3$, so every $7$
consecutive slots contain at most $5$ $\mathsf B$-slots.
\item $K_3$: the $\mathsf A$-slots come in adjacent pairs, one pair every $5$ slots, so every $5$ consecutive slots
contain at most $2$ of them. The slots not labelled $\mathsf B$ have gaps $2,1,4,1,2$; any three consecutive gaps sum
to at most $7$, so every $7$ consecutive slots contain at most $4$ $\mathsf B$-slots.
\end{itemize}
The schedule for $K_1$ agrees, up to a cyclic shift, with the one given in \cite[Section~1]{KK26} for
$(3,5,5,5,7)$. The residual slots form an arithmetic progression with difference $L$. So every $c$ consecutive slots
contain at most $\lceil c/L\rceil$ of them, and by Lemma~\ref{lem:team} team $C$ covers them whenever $c\le zL$. Since
$\D\ge13/12$,
\[
\frac zc\ \ge\ \frac{13}{12}-\frac xa-\frac yb\ =\ \frac3{20},\quad\frac5{42},\quad\frac{47}{420}
\]
for $K_1,K_2,K_3$ respectively. These exceed $1/7$, $1/9$ and $1/10$, so $c<zL$.
\end{proof}

\begin{proof}[Proof of Theorem~\ref{thm:main}]
The lower bound is Theorem~\ref{thm:barrier} with $a\in\{2,3\}$. For the upper bound, let $A$ have at most three
distinct periods and $\D(A)\ge13/12$. If $A$ contains a team $[a;x]$ with $x\ge a$, or has at most two distinct
periods, or has two teams of total density at least $1$, then $A$ is schedulable by Lemma~\ref{lem:basic} and
Theorem~\ref{thm:two}. Otherwise \eqref{eq:assume} holds. If $\{A,B\}$ is an exceptional kernel, we apply
Proposition~\ref{prop:kernels}. Otherwise the fold test succeeds, by Corollary~\ref{cor:large} if $b\ge12$ and by
Proposition~\ref{prop:small} if $b\le11$, and Corollary~\ref{cor:fold} applies.
\end{proof}

\section{Constructive scheduling}

\begin{theorem}\label{thm:alg}
Let an instance satisfy \eqref{eq:assume}, $\D\ge13/12$, and suppose $\{A,B\}$ is not an exceptional kernel. For
$n\ge0$, define
\[
P_A(n)=\Bigl\lfloor\frac{nx}{a}\Bigr\rfloor,\qquad r(n)=n-P_A(n),\qquad P_B(n)=\Bigl\lfloor\frac{y\,r(n)}{\bh}\Bigr\rfloor,
\qquad P_C(n)=r(n)-P_B(n).
\]
Number the agents of each team $X$ by $1,\dots,|X|$. Assign slot $n\ge1$ to the unique team $X\in\{A,B,C\}$ with
$P_X(n)>P_X(n-1)$, and within that team to agent $1+\bigl((P_X(n)-1)\bmod |X|\bigr)$. This is a schedule. The agent assigned to any slot can be computed with $O(1)$ arithmetic
operations, and the schedule is periodic with period dividing $a\bh z/\gcd(z,de)\le a\bh z$. For an exceptional kernel,
the schedule of Proposition~\ref{prop:kernels} is periodic with period dividing $Lyz$.
\end{theorem}

\begin{proof}
Since $P_A(n)+P_B(n)+P_C(n)=n$ and each $P_X$ is non-decreasing, exactly one of them increases at each slot. By
Lemma~\ref{lem:balanced}, $P_A(n)$ counts the elements of $E_{a/x}$ up to $n$, and $r(n)$ counts the residual slots up
to $n$. On the folded calendar, $P_B$ counts the elements of $E_{\bh/y}$, which are assigned to $B$ in the proof of
Theorem~\ref{thm:two}; here $y<\bh$, and the folded instance passes the test $y/\bh+z/\ch\ge1$ by
Corollary~\ref{cor:large} and Proposition~\ref{prop:small}. The assignment within each team is round-robin, as in
Lemma~\ref{lem:team}. Hence the rule reproduces the schedule constructed in Lemma~\ref{lem:fold}. Each query requires $O(1)$
arithmetic operations, assuming the instance is given by its three teams $[a;x],[b;y],[c;z]$; under binary encoding,
the bit complexity of a query is polynomial in the encoding lengths of these parameters and of $n$.

For periodicity, let $Q=a\bh$. Then $P_A(n+Q)=P_A(n)+x\bh$ and $r(n+Q)=r(n)+d\bh$, so $P_B(n+Q)=P_B(n)+yd$ and
$P_C(n+Q)=P_C(n)+de$. Thus the team assignment has period $Q$. During one period, the counts of $A$ and $B$ increase by
multiples of $x$ and $y$, so their agent assignments also repeat. The count of $C$ increases by $de$, so the full
schedule repeats after $Q\cdot z/\gcd(z,de)$ slots. For an exceptional kernel, the team pattern has period $L$, and the
numbers of $\mathsf A$-, $\mathsf B$- and $\mathsf R$-slots per block are $(2,4,1)$, $(2,6,1)$ and $(4,5,1)$ for
$K_1,K_2,K_3$. The count of $A$ per block is always a multiple of $x$, so the agent assignments repeat after $L\cdot
\mathrm{lcm}(y,z)$ slots, and $\mathrm{lcm}(y,z)$ divides $yz$.
\end{proof}

For instance, for $(5,5,8,8,8,8,10,10)$ we have $\tau=3/5$, $\bh=5$ and $\ch=6$, and the theorem gives a schedule
whose team pattern has period $a\bh=25$ and begins
\[
\mathsf{C\,B\,A\,B\,A\,B\,B\,A\,C\,A\,B\,B\,A\,B\,A\,B\,C\,A\,B\,A\,B\,B\,A\,B\,A}\,.
\]

\section{Concluding remarks}

Theorem~\ref{thm:k} and the equality $\delta_3=13/12$ suggest the following.

\begin{conjecture}
For every $k\ge2$, $\displaystyle\delta_k=\sum_{j=0}^{k-2}\frac{1}{2^j+1}+\frac{1}{2^{k-1}}$.
\end{conjecture}

The conjecture holds for $k=2$ and $k=3$. The first open case is $\delta_4=139/120$. It would also be interesting
to characterize all schedulable instances with three distinct periods, and to explain the packing threshold $5/6$
and the covering threshold $13/12$ by a common argument.

\section*{Declarations}

\noindent{\bf Funding.} This research received no external funding.

\noindent{\bf Conflict of interest.} The author declares no conflict of interest.

\noindent{\bf Use of generative AI.} The author used Claude (Anthropic) to assist with mathematical exploration, the
development and checking of proofs, writing the supplementary verification code, and preparing the manuscript. The
author has reviewed all content and takes full responsibility for the results and the manuscript.


\small

 \begin{thebibliography}{00}

\bibitem{CC93} M. Y. Chan, F. Chin, Schedulers for larger classes of pinwheel instances, {\it Algorithmica} {\bf 9}
(1993) 425--462.

\bibitem{FMO26} H. Fujiwara, K. Miyagi, K. Ouchi, Pinwheel scheduling with real periods, {\it Discrete Math. Theor.
Comput. Sci.} {\bf 28}(4) (2026) \#17657.

\bibitem{HMRTV89} R. Holte, A. Mok, L. Rosier, I. Tulchinsky, D. Varvel, The pinwheel: a real-time scheduling
problem, In: {\it Proceedings of the 22nd Hawaii International Conference on System Sciences}, Vol. II, 1989, pp.
693--702.

\bibitem{HRTV92} R. Holte, L. Rosier, I. Tulchinsky, D. Varvel, Pinwheel scheduling with two distinct numbers, {\it
Theoret. Comput. Sci.} {\bf 100} (1992) 105--135.

\bibitem{Kaw26} A. Kawamura, Proof of the density threshold conjecture for pinwheel scheduling, {\it Proc. Natl.
Acad. Sci. USA} {\bf 123}(32) (2026) e2530214123; Correction, {\it Proc. Natl. Acad. Sci. USA} {\bf 123}(44) (2026)
e2634138123.

\bibitem{KK26} A. Kawamura, Y. Kobayashi, A computer-assisted proof of the optimal density bound for pinwheel
covering, In: P. Bille, S. Pettie, S. Storandt (Eds.), {\it 34th Annual European Symposium on Algorithms (ESA
2026)}, Leibniz Int. Proc. Inform. {\bf 388}, Schloss Dagstuhl, 2026, pp. 83:1--83:7.

\bibitem{KKK25} A. Kawamura, Y. Kobayashi, Y. Kusano, Pinwheel covering, In: I. Finocchi, L. Georgiadis (Eds.),
{\it Algorithms and Complexity, CIAC 2025, Part II}, Lecture Notes in Comput. Sci. {\bf 15680}, Springer, Cham, 2025,
pp. 185--199.

\bibitem{KS20} A. Kawamura, M. Soejima, Simple strategies versus optimal schedules in multi-agent patrolling, {\it
Theoret. Comput. Sci.} {\bf 839} (2020) 195--206.

\bibitem{KM26} R. Kleinberg, A. Mishra, NP-hardness and a PTAS for the pinwheel problem, arXiv:2604.13974 (2026).

\bibitem{LL97} S.-S. Lin, K.-J. Lin, A pinwheel scheduler for three distinct numbers with a tight schedulability
bound, {\it Algorithmica} {\bf 19} (1997) 411--426.

\bibitem{Mis26} A. Mishra, An optimal density bound for discretized point patrolling, In: {\it Proceedings of the
2026 Annual ACM-SIAM Symposium on Discrete Algorithms (SODA)}, SIAM, Philadelphia, 2026, pp. 2846--2875.

\end{thebibliography}
\end{document}